\ifdefined\pdftexversion\pdfoutput=1\fi 
\documentclass[10pt]{article}
\usepackage[margin=1in]{geometry}
\usepackage{amsmath,amssymb,amsthm}
\usepackage{booktabs}
\usepackage{longtable}
\usepackage{array}
\usepackage{xcolor}
\usepackage{tikz}
\usetikzlibrary{arrows.meta,positioning}
\usepackage[hidelinks]{hyperref}
\usepackage[authoryear,round]{natbib}
\renewcommand{\_}{\textunderscore\hspace{0pt}}

\hypersetup{
  pdftitle={Machine-Checked Type I Error Control: Bounding Decision Uncertainty in Adaptive Clinical Trial Designs},
  pdfauthor={Lei Yang, Fei Jiang, Yi Wang, Tianyu Ding}}
\newcommand{\code}[1]{\texttt{#1}}
\newtheorem{theorem}{Theorem}
\newcommand{\screenDocs}{3,143}

\title{Machine-Checked Type~I Error Control: Bounding Decision Uncertainty in Adaptive Clinical
Trial Designs}
\author{Lei Yang\thanks{Corresponding author: \href{mailto:yangleicq@gmail.com}{yangleicq@gmail.com}}
  \quad Fei Jiang \quad Yi Wang \quad Tianyu Ding \\[0.5ex]
  \normalsize Independent Researchers}
\date{}

\begin{document}
\maketitle

\begin{abstract}
Confirmatory adaptive clinical trials must keep the type~I error rate, the probability that
chance alone produces a false claim of efficacy, at most a prespecified level $\alpha$; this bound
is the trial's guarantee on the uncertainty of its conclusion. Adaptive designs put the bound at
risk, because interim decisions react to the same data the bound describes, and the conditions
that preserve it are checked by hand. We present \code{AdaptCert}, a Lean~4 formalization of
adaptive clinical trial theory that uses only Lean's standard axioms. It proves the
M\"uller--Sch\"afer conditional error principle (deriving the conditional error budget from the
pre-planned design for graphical procedures),
inverse-normal and Bauer--K\"ohne Fisher combination tests, two-stage group-sequential stopping,
and strong family-wise error rate (FWER) control for adaptive closed testing (weighted Bonferroni,
graphical, and co-primary procedures, plus Simes and Dunnett under their respective dependence
assumptions). Machine-checked counterexamples show that data-dependent weights,
reuse of stage-1 patients, design-dependent stage-1 cut-offs and omitted intersection tests can
each inflate the error. On these proofs we build \code{adaptcert-check}, which tests a structured
protocol description against the theorems' conditions; each certificate names the theorems it
rests on and lists the remaining modeling assumptions, and each rejection names the failed
condition. We encoded two of three trials from the literature
and 14 of 41 adaptive trials found by screening \screenDocs{} protocols and statistical
analysis plans posted on ClinicalTrials.gov; the others need features outside the current
language. Of these 16 trials, 12 had a certified encoding:
five directly from posted parameters and seven with additional assumptions, reconstructed
parameters or restricted scope. Rejections
named specific gaps such as data-dependent weights (IMPACT), a design-dependent follow-up cut-off
(MACiTEPH secondaries) and an intersection test redacted from the posted protocol (NAVIGATE). A certificate turns the
claim that an adaptive design keeps the false-positive probability at most $\alpha$ into a
machine-checked theorem and states the conditions under which it holds. Code:
\url{https://github.com/yangleicq/adaptcert}.
\end{abstract}


\section{Introduction}\label{sec:intro}

Adaptive clinical trials allow pre-planned or unplanned modifications to an ongoing confirmatory
study based on interim data: increasing sample size after an unblinded variance or effect-size
check \citep{cui1999modification,lehmacher1999adaptive}, dropping inferior treatment arms in a
seamless phase~II/III trial \citep{posch2005testing,bretz2006confirmatory}, enriching a biomarker
subpopulation \citep{brannath2009confirmatory}, or reallocating $\alpha$ across remaining
hypotheses \citep{klinglmueller2014adaptive}. Regulatory authorities emphasize that such
adaptations are acceptable in confirmatory trials only when the overall type~I error rate (or
strong family-wise error rate, FWER, across multiple hypotheses) is strictly controlled \citep{fda2019adaptive,ema2007reflection,ich1998e9}.

Why does this need formal verification? A \emph{static} graphical multiplicity
procedure \citep{bretz2009graphical} is valid when its initial weights are nonnegative and sum to
at most one and each hypothesis passes on at most all of its weight to the others; checking this
takes a few lines of arithmetic. By contrast,
type~I error control in an \emph{adaptive} trial is fundamentally an information-flow and
conditional-probability problem. Seemingly minor mistakes silently inflate the type~I error rate:
\begin{itemize}
  \item weighting stage-2 data by the \emph{adapted} sample size rather than pre-specified weights;
  \item violating conditional super-uniformity (\emph{$p$-clud}) of stage-2 $p$-values given
  stage-1 data, for example through correlated surrogate or pipeline-patient information in
  survival trials \citep{bauer2004modification,jenkins2011adaptive};
  \item dropping treatment arms or subgroups at interim while omitting their intersection
  hypotheses from the closed-testing procedure; or
  \item peeking at stage-1 data and re-testing at an unadjusted nominal level.
\end{itemize}
Reviewing these invariants by reading prose statistical analysis plans (SAPs) is error-prone, and
Monte Carlo simulation cannot
prove type~I error control across all nuisance parameters and adaptation rules.

Industries in which an error is expensive, hard to detect and impossible to undo after release
have adopted formal verification for this reason \citep{woodcock2009formal}: processor arithmetic
\citep{harrison2003intel,kaivola2009replacing}, avionics certified under DO-333
\citep{souyris2009avionics,rtca2011do333}, operating-system kernels, compilers and cryptographic
libraries \citep{klein2009sel4,leroy2009compcert,zinzindohoue2017hacl,erbsen2019fiat}, and
distributed cloud protocols \citep{newcombe2015aws}. Confirmatory clinical trial design shares the
high cost of error. A trial takes years, exposes
participants to an experimental treatment, and provides evidence for regulatory decisions that
affect large patient populations; type~I error control is one of the conditions that evidence must
meet. An error in the design can make that evidence unreliable, is rarely visible in the reported
results, and once the data are unblinded cannot be corrected without a new study.

Mathematics now relies on the same kind of checking: in 2026, machine-checked proofs of Fermat's
Last Theorem and of the Riemann hypothesis were completed in Lean~4, the proof assistant
\code{AdaptCert} is built on \citep{anthropic2026flt,alpoge2026rh,sutherland2026rh,moskowitz2026rh}.
AI tools now make new adaptive
designs cheap to propose, while expert review capacity grows slowly; machine-checked proof scales
with the rate of invention because the checker, not the reviewer, reads every step. Reviewers
can then concentrate on whether the model fits the trial.

Our thesis is that \emph{within a formal model of the trial, verification rules out an entire
class of errors (procedure logic and multiplicity) and makes every remaining assumption explicit
and auditable.} Correspondence between the real trial and the formal model is stated explicitly as
one of the listed assumptions.
Section~\ref{sec:intro-reviewer} explains what this means in practice for a regulatory reviewer.

We present \code{AdaptCert}, a Lean~4 formalization that puts confirmatory adaptive trial theory on
a machine-checked foundation. Our contributions are:
\begin{enumerate}
  \item \textbf{Markov-kernel formalization of two-stage adaptive trials.} We model the law of
  the stage-2 data as a Markov kernel, a probability distribution that depends on the stage-1
  outcome. Any adaptation that is a measurable function of the stage-1 data is then captured by
  composing the stage-1 law with this kernel in Lean's mathematical library, Mathlib
  (Section~\ref{sec:background}).
  \item \textbf{Machine-checked core theorems.} We prove the integration step of the
  M\"uller--Sch\"afer Conditional Error Principle (\code{condError\_le}) and, for graphical
  designs, derive its conditional error budget from the pre-planned design
  (\code{preCondError\_lintegral\_le}); we also prove the exact null law of the inverse-normal combination test under
  arbitrary adaptation (\code{invNormal\_law}), and the Bauer--K\"ohne bound for Fisher's
  combination test with early stopping (\code{bauerKoehne\_le}). We also derive \emph{$p$-clud}
  from an information-flow model (\code{condSuperUniform\_of\_design}) and prove strong FWER
  control for adaptive closed testing (\code{adaptive\_closed\_fwer\_le}) and adaptive graphical
  designs (\code{adaptive\_graph\_fwer\_le}), alongside two-stage group-sequential, closed Simes,
  and closed Dunnett extensions. Machine-checked counterexamples show that reusing stage-1
  patients, choosing combination weights at the interim, omitting the adjusted intersection test,
  and using a design-dependent stage-1 cut-off can each inflate the error.
  \item \textbf{Composition with graphical multiplicity and data-generating-process (DGP)
  certification.} We formalize a
  graphical multiplicity layer (including order independence of the graph update,
  \code{remove\_comm}, and strong FWER control for every rejection order, \code{fwer\_le}) and
  compose it with \code{dgptype} \citep{yang2026dgptype} to discharge distributional null
  assumptions for Gaussian point nulls.
  \item \textbf{A verified protocol checker.} \code{adaptcert-check} automatically checks a
  structured protocol description (cohort-level data flow, weight specification, intersection
  tests, adaptation kinds, and interim boundaries). Its soundness theorems hold for every
  statistical trial model (realization) compatible with the protocol's declared structure, so the
  proof consumes every check apart from two well-formedness conditions and one scope restriction
  (Section~\ref{sec:checker}). Every certificate lists the remaining modeling assumptions; every
  rejection names the failed condition and the theorem behind it.
\end{enumerate}

\subsection{What formal verification offers a regulatory reviewer}\label{sec:intro-reviewer}

A sponsor usually supports a claim of type~I error control for an adaptive design with three kinds
of evidence: a citation to a published method, such as the inverse-normal combination test;
simulations of the design under selected scenarios; and the reviewer's own reading of the protocol
and statistical analysis plan. Each leaves a gap. A published theorem applies only if the design
meets its conditions, and checking that match is done by hand. Simulation reports the error rate in
the scenarios that were run, not in those that were not. Reading a long prose document for subtle
conditions, such as which patients' data the interim analysis saw or whether the combination
weights were fixed in advance, is slow and easy to get wrong. The draft ICH~E20 guideline makes
these conditions explicit: ``Type~I error probability control requires the pre-specification of
criteria for early efficacy stopping or rules for combining evidence across stages''
\citep{ich2025e20}.

Formal verification does three things for a reviewer, none of which requires reading a proof.

\begin{enumerate}
  \item \textbf{The argument is checked by a computer, step by step.} The statement ``the type~I
  error rate is at most~$\alpha$'' is proved in Lean, a proof assistant that accepts a proof only if
  every step follows from the previous ones. The reviewer does not need to trust the authors'
  derivation, only a small and widely used checking program. This is the assurance a reviewer
  needs: confidence that a result is correct which does not depend on re-deriving its proof.
  \item \textbf{It covers every case, not a sample.} The unconditional bound holds for every
  interim decision rule the protocol permits, every value of the nuisance parameters within the
  null model, and every combination of true and false null hypotheses. This complements
  simulation rather than replacing it: simulation remains the tool for power, expected sample size
  and other operating characteristics.
  \item \textbf{The protocol is checked against the theorem's conditions, and what is left over is
  listed.} \code{adaptcert-check} reads a structured description of the protocol and checks the
  conditions the proofs need: separate patient cohorts for each stage, combination weights and
  follow-up cut-offs fixed before the interim, and a test for every intersection hypothesis. A
  \code{CERTIFIED} verdict lists the theorems used and the assumptions the checker relies on but
  cannot check. A \code{REJECTED} verdict names the condition that fails. For the main failures
  (data-dependent weights, reuse of stage-1 patients, design-dependent cut-offs and omitted
  intersection hypotheses) we give machine-checked examples in which the type~I error exceeds
  $\alpha$.
\end{enumerate}

For example, the IMPACT protocol (Section~\ref{sec:eval}) defines its inverse-normal weights in
terms of the re-estimated stage-2 sample size, while its own conditional error function assumes
equal weights. The checker flags the data-dependent weights, an inconsistency that is easy to miss
in a long document. A rejection identifies what the posted documents lack for certification. If
the protocol were prespecified in this structured form, no rejection could stem from missing
information; each would name a sufficient condition that the design does not meet
(Section~\ref{sec:eval}).

Table~\ref{tab:reviewer} summarizes the division of labor. Formal verification moves the
reviewer's effort from re-deriving and cross-checking the statistical argument to judging a short,
explicit list of assumptions.

\begin{table}[!tbp]
\centering
\small
\begin{tabular}{*{3}{>{\raggedright\arraybackslash}p{4.6cm}}}
\toprule
Reviewer question & Answered by \code{AdaptCert} & Still the reviewer's judgment \\
\midrule
Does the adaptive procedure keep the type~I error rate or FWER at most~$\alpha$ for every
adaptation the protocol allows? &
Proved, for designs within scope, when the verdict is \code{CERTIFIED}. &
None for the procedure itself, except the interim conditional-error computation when weights are
reallocated. \\
Did the interim analysis see only stage-1 data, with stage-2 patients kept separate? &
Checked against the data flow the protocol declares. &
Whether the trial was conducted as declared. \\
Were weights, cut-offs and intersection tests fixed before the interim? &
Checked against the encoded declaration. &
Whether the encoding matches the protocol documents. \\
Are the stage-wise $p$-values valid under the null hypothesis? &
Assumed, and listed in the verdict. &
Test and model assumptions, for example normal approximations and log-rank increments. \\
Operational bias, missing data, analysis software &
Outside the model, and listed in the verdict. &
Conventional review. \\
Group-sequential efficacy stopping at the interim &
Proved for two-stage inverse-normal designs with explicit boundaries; $K \ge 3$ stages remain future work (Section~\ref{sec:planned}). &
Whether boundaries match the charter; conventional review for $K \ge 3$ stages. \\
\bottomrule
\end{tabular}
\caption{What a certified verdict establishes and what remains for regulatory
review.}\label{tab:reviewer}
\end{table}

\section{Background: Regulatory Adaptive Designs}\label{sec:background}

In a two-stage adaptive trial, stage~1 produces data $\omega_1 \in \Omega_1$ with law $\mu_1$.
Based on $\omega_1$, the trial may adapt stage~2 (changing sample size, dropping arms, enriching a
subgroup, or revising the test statistic), inducing a stage-2 law $\kappa(\omega_1, \cdot)$ on
$\Omega_2$. Under the null hypothesis $H_0$:
\begin{itemize}
  \item \textbf{Conditional super-uniformity (\emph{$p$-clud}).} A stage-2 $p$-value
  $p_2(\omega_1, \omega_2)$ satisfies the \emph{$p$-clud} condition \citep{brannath2002recursive} if
  $\mathbb{P}(p_2 \le u \mid \omega_1) \le u$ for every stage-1 outcome $\omega_1$ and
  $u \in [0, 1]$ (in Lean, $\le \max(u, 0)$ for all real $u$).
  \item \textbf{Conditional Error Principle.} \citet{muller2004general} observed that if a
  pre-planned test has conditional type~I error function $A(\omega_1) \in [0, 1]$ with
  $\mathbb{E}[A] \le \alpha$, then replacing stage~2 by \emph{any} $\omega_1$-adapted test
  $\phi_2$ whose conditional type~I error satisfies $\mathbb{E}[\phi_2 \mid \omega_1] \le A(\omega_1)$
  preserves unconditional type~I error $\le \alpha$.
  \item \textbf{Combination tests.} Fisher's product test \citep{bauer1994evaluation} and the
  inverse-normal / Cui--Hung--Wang test \citep{cui1999modification,lehmacher1999adaptive} combine
  the stage-1 $p$-value $p_1(\omega_1)$ and the stage-2 $p$-value $p_2$ via pre-specified weights
  $w_1, w_2$; each reduces to a stage-1-determined
  stage-2 rejection threshold $p_2 \le \tau(\omega_1)$ with $\mathbb{E}[\tau] \le \alpha$.
  \item \textbf{Adaptive closed testing and graphical reallocation.} For $m$ hypotheses
  $H_1,\dots,H_m$, the closed-testing principle \citep{marcus1976closed} rejects $H_i$ iff every
  intersection $H_J$ ($i \in J$) is rejected by a valid level-$\alpha$ local test. Combining
  closed testing with the Conditional Error Principle yields strong FWER control under adaptive arm
  selection \citep{posch2005testing,bretz2006confirmatory}, population enrichment
  \citep{brannath2009confirmatory}, and data-dependent reallocation of conditional error on a
  multiplicity graph \citep{klinglmueller2014adaptive}.
\end{itemize}

\section{Lean~4 Formalization}\label{sec:lean}

Table~\ref{tab:theorems} summarizes the theorems proved in \code{lean/AdaptCert/}. Every theorem
is audited by \code{AxiomAudit.lean} and depends only on Lean's three standard mathematical axioms
(\code{propext}, \code{Classical.choice}, \code{Quot.sound}), with zero \code{sorry} placeholders
(no unproven steps). Figure~\ref{fig:modules} shows how the modules build on one another: the
conditional error principle and the graphical multiplicity layer are proved once, adaptive closed
testing builds on both, and the closed Simes and Dunnett procedures reuse its closure lemma
instead of repeating the argument.

\begin{figure}[!tbp]
\centering
\begin{tikzpicture}[
  >=Stealth,
  mod/.style={draw, rounded corners, align=center, font=\small, inner sep=3pt,
    text width=3.0cm, minimum height=0.95cm},
  found/.style={mod, fill=blue!5},
  meth/.style={mod, fill=green!5},
  cex/.style={mod, fill=red!5},
  dep/.style={->},
  wit/.style={->, dashed}
]
  \newcommand{\modname}[1]{\\[-1pt]{\scriptsize\code{#1}}}
  \node[found] (G)  at (0,0)      {Graphical multiplicity\modname{Graph, Bretz, Soundness}};
  \node[meth]  (PC) at (0,-1.875) {\emph{$p$-clud} from the design\modname{PClud}};
  \node[found] (C)  at (0,-3.75)  {Conditional\\error principle\modname{ConditionalError}};
  \node[meth]  (IN) at (4.2,0)    {Inverse normal\modname{InverseNormal}};
  \node[meth]  (AC) at (4.2,-3.75){Adaptive closed testing\modname{AdaptiveClosure}};
  \node[cex]   (CX) at (4.2,-5)   {Counterexamples\modname{Counterexamples}};
  \node[meth]  (FI) at (4.2,-6.25){Fisher / Bauer--K\"ohne\modname{Fisher}};
  \node[meth]  (GS) at (8.4,0)    {Group sequential\modname{GroupSeq}};
  \node[meth]  (DU) at (8.4,-1.25){Closed Dunnett\modname{Dunnett}};
  \node[meth]  (SI) at (8.4,-2.5) {Closed Simes (PRDS)\modname{Simes}};
  \node[mod, fill=orange!8, text width=3.3cm, minimum height=7.2cm] (P) at (12.7,-3.125)
    {\textbf{Protocol checker}\modname{Protocol}\\[4pt]{\scriptsize\code{checkProtocol\_eq\_nil\_iff}}\\{\scriptsize\code{protocol\_sound\_*}}};

  \draw[dep] (G) -- (PC);
  \draw[dep] (C) -- (PC);
  \draw[dep] (G.south east) -- (AC.north west);
  \draw[dep] (C) -- (AC);
  \draw[dep] (C.south east) -- (CX.west);
  \draw[dep] (C.south) |- (FI.west);
  \draw[dep] (AC) -- (CX);
  \draw[dep] (AC.north east) -- (DU.south west);
  \draw[dep] (AC.east) -- (SI.west);
  \draw[dep] (IN) -- (GS);
  \draw[dep] (GS) -- (DU);

  \draw[dep] (GS) -- (GS -| P.west);
  \draw[dep] (DU) -- (DU -| P.west);
  \draw[dep] (SI) -- (SI -| P.west);
  \draw[dep] (AC) -- (AC -| P.west);
  \draw[wit] (CX) -- node[above, font=\scriptsize, pos=0.62] {cited as violation witnesses} (CX -| P.west);
  \draw[dep] (FI) -- (FI -| P.west);
  \draw[dep] (IN.north) -- ++(0,0.3) -| ([xshift=-0.6cm]P.north);
  \draw[dep] (G.north) -- ++(0,0.55) -| ([xshift=0.6cm]P.north);
\end{tikzpicture}
\caption{Proof dependencies between the \code{AdaptCert} modules. An arrow $A \to B$ means that a
proof in $B$ uses a result of $A$; the dashed arrow marks counterexamples that the checker names to
justify a rejection without using them in a proof. \code{Bridge} (composition with
\code{dgptype}) and the command-line front end are omitted.}\label{fig:modules}
\end{figure}

{\small
\begin{longtable}{@{}>{\raggedright\arraybackslash}p{4.6cm}l>{\raggedright\arraybackslash}p{7.5cm}@{}}
\caption{Machine-checked theorems in \code{AdaptCert} (zero \code{sorry}; standard Lean axioms only).}\label{tab:theorems}\\
\toprule
Theorem & Module & Statement \\
\midrule
\endfirsthead
\toprule
Theorem & Module & Statement \\
\midrule
\endhead
\code{condError\_le} & \code{ConditionalError} & Integration step of the M\"uller--Sch\"afer Conditional Error Principle for any stage-2 kernel $\kappa$: a conditional rejection probability a.e.\ at most $A(\omega_1)$ with $\int A\,d\mu_1 \le \alpha$ gives error $\le \alpha$. $A$ is a premise; \code{preCondError} derives it from a pre-planned graph. \\
\code{combTest\_le} & \code{ConditionalError} & Threshold combination-test soundness under \code{CondSuperUniform} (\emph{$p$-clud}). \\
\code{naive\_retest\_inflates} & \code{ConditionalError} & Naive two-stage re-testing has exact error $2\alpha - \alpha^2 > \alpha$ for $0<\alpha<1$. \\
\code{invNormal\_law}, \code{invNormal\_exact} & \code{InverseNormal} & For stage-wise $z$-statistics $Z_1, Z_2$ and constant weights $w_1^2+w_2^2=1$, $w_1Z_1+w_2Z_2 \sim N(0,1)$ exactly under any adaptive stage-2 kernel with conditionally standard normal $Z_2$; independence is derived. \\
\code{bauerKoehne\_le} & \code{Fisher} & Fisher combination with early stopping ($0<c\le\alpha_1<\alpha_0\le1$): error $\le \alpha_1 + c(\log\alpha_0-\log\alpha_1)$. \\
\code{condSuperUniform\_of\_design} & \code{PClud} & \emph{$p$-clud} derived when stage-2 data depend on stage~1 only through the chosen design. \\
\code{pipeline\_inflates} & \code{PClud} & Reusing stage-1 patients in stage~2 breaks \emph{$p$-clud} and doubles the error while the conditional error budget holds. \\
\code{dataDependentWeights\_inflates} & \code{Counterexamples} & Interim choice of combination weights: \emph{$p$-clud} holds, budget fails, error $2\alpha-\alpha^2$. \\
\code{omitClosure\_fwer\_inflates} & \code{Counterexamples} & Testing the intersection of two true nulls at the unadjusted level (no Bonferroni-adjusted intersection test): FWER $2\alpha-\alpha^2$. The example has no adaptation or arm selection. \\
\code{adaptive\_closed\_fwer\_le} & \code{AdaptiveClosure} & Strong FWER $\le \alpha$ for adaptive closed testing (arm dropping / enrichment), given a conditional error function for the true-null intersection that integrates to at most $\alpha$ (a premise). \\
\code{graph\_run\_closed} & \code{AdaptiveClosure} & On a certified graph, each shortcut rejection using ordinary $p$-values is also a closed weighted-Bonferroni rejection. \\
\code{preCondError\_lintegral\_le}, \code{adaptive\_graph\_fwer\_le} & \code{AdaptiveClosure} & Conditional error budget computed from a \code{Certified} pre-planned graph integrates to $\le\alpha$; any adaptation respecting it keeps strong FWER $\le \alpha$. \\
\code{log\_le\_logUpper} & \code{Protocol} & Decidable rational upper bound on $\log x$ ($x \ge 1$) used for the Fisher budget. \\
\code{checkProtocol\_eq\_nil\_iff} & \code{Protocol} & The checker accepts exactly the protocols meeting its declarative specification. \\
\code{protocol\_sound\_invNormal}, \code{protocol\_sound\_fisher} & \code{Protocol} & Every accepted inverse-normal protocol with a graph, explicit or co-primary closure and no interim efficacy stop, and every accepted single-hypothesis Bauer--K\"ohne protocol, controls strong FWER at its level in every realization admitted by its declared structure. Group-sequential, Simes and Dunnett protocols have their own rows. \\
\code{flow\_check\_necessary}, \code{cutoff\_check\_necessary} & \code{Protocol} & A protocol failing only the information-flow check, and one failing only the stage-1 cut-off check, each have a realization with type~I error above its level. \\
\code{incr\_joint\_law} & \code{Protocol} & If for every fixed design the stage-2 increment is independent of the interim statistic $S$ and the decision is $g(S)$ (countable design space), the pair $(S, \text{increment})$ keeps the product law. \\
\code{localTest\_subset\_bonf} & \code{Protocol} & The co-primary local test lies inside a weighted-Bonferroni test with budget~1, so intersection--union claims are closed tests. \\
\code{gs\_prob\_le\_gsUpperBound}, \code{invNormal\_gs\_le}, \code{protocol\_sound\_invNormal\_gs} & \code{GroupSeq}, \code{Protocol} & Verified rational upper bound on $P(Z_1 \ge c_1 \lor \sqrt{t}Z_1 + \sqrt{1-t}Z_2 \ge c_2)$ and strong FWER control for two-stage group-sequential inverse-normal designs. \\
\code{protocol\_sound\_invNormal\_gs\_coPrimary} & \code{Protocol} & With group-sequential boundaries, the co-primary procedure (all hypotheses rejected together iff each crosses its interim or final boundary) controls strong FWER. \\
\code{simes\_le}, \code{adaptive\_simes\_closed\_fwer\_le}, \code{protocol\_sound\_invNormal\_simes} & \code{Simes}, \code{Protocol} & Simes inequality under positive regression dependence on a subset (PRDS; Benjamini--Yekutieli), in a form that requires exactly uniform true-null $p$-values, and strong FWER control for adaptive closed Simes designs (any $m$; Hommel's procedure for $m = 2$) without dropped arms. \\
\code{dunnett\_integral\_le\_upper}, \code{adaptive\_dunnett\_closed\_fwer\_le}, \code{protocol\_sound\_invNormal\_dunnett} & \code{Dunnett}, \code{Protocol} & Verified rational upper bound on the equicorrelated Dunnett rejection probability and strong FWER control for adaptive closed Dunnett designs, given the equicorrelated Gaussian bound for the realized statistics (a premise). \\
\code{fwer\_le}, \code{certified\_of\_valid}, \code{remove\_comm} & \code{Graph}, \code{Bretz}, \code{Soundness} & Single-stage graphical multiplicity certification, order independence of the graph update, and strong FWER control for every rejection order. \\
\code{fwer\_gaussianPValues} & \code{Bridge} & End-to-end composition with \code{dgptype}'s Gaussian $p$-value contract for point nulls $\mu_i = 0$. \\
\bottomrule
\end{longtable}}

\subsection{Two-Stage Conditional Error via Markov Kernels}
Modeling a two-stage adaptive trial as a stage-1 measure $\mu_1$ on $\Omega_1$ composed with a
Markov kernel $\kappa : \Omega_1 \rightsquigarrow \Omega_2$ (a conditional probability
distribution given $\omega_1$) avoids ad-hoc conditioning machinery and directly expresses
arbitrary stage-1-dependent adaptations. Writing $\mu_1 \otimes_m \kappa$ for the resulting joint
distribution of stage~1 and stage~2, Mathlib's \code{Measure.compProd\_apply} gives, for any
measurable rejection region $R \subseteq \Omega_1 \times \Omega_2$,
\[
  (\mu_1 \otimes_m \kappa)(R)
  = \int_{\Omega_1} \kappa(\omega_1)(\{\omega_2 : (\omega_1, \omega_2) \in R\})\, d\mu_1(\omega_1).
\]
If the integrand is bounded almost everywhere by a pre-planned conditional error function
$A(\omega_1)$ satisfying $\int A\, d\mu_1 \le \alpha$, monotonicity of the Lebesgue integral
immediately yields $(\mu_1 \otimes_m \kappa)(R) \le \alpha$ (\code{condError\_le}). The theorem
leaves $A$ arbitrary: that $A$ is the conditional error of a pre-planned level-$\alpha$ test is
not part of its statement. \code{condError\_le} is the measure-theoretic step of the principle;
for graphical designs, $A$ is derived from the pre-planned design below
(\code{preCondError\_lintegral\_le}).
Under \code{CondSuperUniform $\kappa$ $p_2$}, any threshold-defined combination test
$R = \{(\omega_1,\omega_2) : p_2(\omega_1,\omega_2) \le \tau(\omega_1)\}$ with
$\int \max(\tau, 0)\, d\mu_1 \le \alpha$ satisfies the premise pointwise (\code{combTest\_le}).

These two foundational lemmas isolate the general conditional-error machinery; the remaining
modules discharge their premises for concrete trial designs.

\paragraph{Inverse-normal combination.} On the $z$-scale, suppose $Z_1 \sim N(0,1)$ under $\mu_1$
and, for every stage-1 outcome $\omega_1$, the stage-2 statistic satisfies
$Z_2(\omega_1,\cdot) \sim N(0,1)$ under $\kappa(\omega_1)$, whatever stage-2 design (for example a
re-estimated sample size) was chosen. We prove that $(Z_1, Z_2)$ is then distributed as
$N(0,1)\otimes N(0,1)$ under $\mu_1 \otimes_m \kappa$ (\code{jointLaw\_eq\_prod}): a constant
conditional law forces independence. With pre-specified constant weights $w_1^2 + w_2^2 = 1$,
$w_1 Z_1 + w_2 Z_2 \sim N(0,1)$ exactly (\code{invNormal\_law}), so the rejection probability of
$\{c \le w_1Z_1 + w_2Z_2\}$ equals the probability that a standard normal variable is at least $c$
(\code{invNormal\_exact}).

\paragraph{Fisher's combination with early stopping.} In the Bauer--K\"ohne design
\citep{bauer1994evaluation}, the trial rejects at stage~1 if $p_1 \le \alpha_1$, stops for
futility if $p_1 \ge \alpha_0$, and otherwise rejects at stage~2 if $p_1 p_2 \le c$. Whenever
$p_1 \sim U[0,1]$, \emph{$p$-clud} holds, and $0 < c \le \alpha_1 < \alpha_0 \le 1$, we prove that
the type~I error is at most $\alpha_1 + c(\log\alpha_0 - \log\alpha_1)$ (\code{bauerKoehne\_le}).
The condition $c \le \alpha_1$ keeps the conditional error $c/p_1$ at most $1$ on the continuation
region, and the logarithmic integral is evaluated directly in Lean.

\paragraph{Deriving \emph{$p$-clud}.} Rather than assuming \code{CondSuperUniform}, we model the
interim decision as a measurable rule $d : \Omega_1 \to D$ into a design space and the stage-2
data law as a Markov kernel $\nu : D \rightsquigarrow \Omega_2$ that depends on stage~1 only
through $d$ (new patients only). Given a pre-specified stage-2 test $q_\delta$ for each design
$\delta$ that is super-uniform under $\nu(\delta)$, \emph{$p$-clud} holds automatically for the
adapted kernel $\nu \circ d$ (\code{condSuperUniform\_of\_design}). Because $\nu$ takes only the
chosen design $\delta$---and not the raw stage-1 data $\omega_1$---as input, information-flow
separation is built directly into the model structure.

\paragraph{Premises that cannot be dropped.} For three premises we prove counterexamples inside the
same kernel framework, each identifying the premise that fails:
\begin{itemize}
  \item \emph{Reused stage-1 patients} (\code{pipeline\_inflates}): when the stage-2 $p$-value is
  computed from data that informed the interim decision, \emph{$p$-clud} fails
  (\code{pipeline\_not\_condSuperUniform}). With a threshold rule whose conditional error budget is
  exactly $\alpha$, the type~I error is $2\alpha$ for $0 < \alpha \le 1/4$. This is an extreme
  stylized version of the overrunning-patient problem in time-to-event trials
  \citep{bauer2004modification,jenkins2011adaptive}.
  \item \emph{Data-dependent combination weights}: choosing weights $(1,0)$ or $(0,1)$ after
  seeing $p_1$ (\code{dataDependent\allowbreak Weights\_\allowbreak budget\_fails},
  \code{dataDependent\allowbreak Weights\_\allowbreak inflates}) leaves \emph{$p$-clud} intact but
  breaks the
  conditional error budget, and the error is $2\alpha - \alpha^2$. This is the naive
  peek-and-retest rule (\code{naive\_retest\_inflates}) expressed in the kernel framework.
  \item \emph{Omitted closure} (\code{omitClosure\_fwer\_inflates}): with two true nulls and
  independent uniform $p$-values, testing the intersection at the unadjusted level $\alpha$,
  which is what a closed test without an adjusted intersection test does, gives FWER
  $2\alpha - \alpha^2$. The Bonferroni-closed family controls FWER at $\alpha$
  (\code{bonferroniClosure\_fwer\_le}). The example isolates the missing adjustment; it models
  no adaptation and no arm selection.
\end{itemize}

\subsection{Adaptive Closed Testing and Graphical Reallocation}
For $m$ hypotheses, let $R_J \subseteq \Omega_1 \times \Omega_2$ be the rejection region of the
local test of the intersection hypothesis $H_J$, and let $I_0$ be the set of true null hypotheses.
The closed procedure rejects $H_i$ at outcome $\omega$ when $\omega \in R_J$ for every intersection
$J \ni i$ (\code{ClosedRejects}). Rejecting any true null $i \in I_0$ forces $\omega \in R_{I_0}$
(\code{closedRejectsSome\_subset}), so applying \code{condError\_le} to $R_{I_0}$ yields strong
FWER control at level $\alpha$ (\code{adaptive\_closed\_fwer\_le}), given a conditional error
function for $R_{I_0}$ that integrates to at most $\alpha$. This function is a premise of the
theorem; the next paragraphs derive it from a pre-planned graph.

For multiplicity graphs, we first connect the sequentially rejective graphical procedure to
closed testing. A graph $s_0$ consists of initial weights and transition weights. Removing the
hypotheses outside $J$ yields the graph of $H_J$, whose weights $w_j(J)$, $j \in J$, serve as the
local Bonferroni weights (\code{stateOf}). Three properties are checked: the graph reached does not
depend on the order in which hypotheses are removed (\code{Commutes}); removing a hypothesis never
lowers the weight of another (\code{Mono}); and in every intersection the weights are nonnegative
and sum to at most one (\code{Budget}). Together they form \code{Certified}. For a graph with the
first two properties, every hypothesis rejected in any valid run is also rejected by the closed
weighted-Bonferroni test with weights $w(J)$ (\code{graph\_run\_closed},
\code{rejectsSome\_subset\_closed}).

Following \citet{klinglmueller2014adaptive}, the conditional error budget of an adaptive graphical
design is then \emph{computed} from the pre-planned design rather than assumed. For a pre-planned
stage-2 kernel $\kappa_0$ and pre-planned combination $p$-values $q$, define
$A_J(\omega_1) = \kappa_0(\omega_1)(\{\omega_2 : \exists j \in J,\ q_j(\omega_1,\omega_2) \le \alpha
w_j(J)\})$, the conditional probability given $\omega_1$ that the pre-planned test rejects $H_J$.
If $s_0$ is \code{Certified} and the pre-planned $q_i$ are super-uniform for the true
nulls, then $\int A_{I_0}\, d\mu_1 \le \alpha$ (\code{preCondError\_lintegral\_le}). Any adapted
stage-2 kernel $\kappa$ and adapted local tests $R_J$ whose conditional probability of $R_{I_0}$
given $\omega_1$ is at most $A_{I_0}(\omega_1)$ almost surely keep the strong FWER
of the closed procedure at most $\alpha$ (\code{adaptive\_graph\_fwer\_le}). Without adaptation,
the same premises give FWER control for the graphical procedure itself
(\code{graph\_fwer\_le\_prod}). The remaining assumptions are the validity of the pre-planned
$p$-values and the interim inequality, which is what a reviewer checks at the interim analysis.

\section{A Verified Protocol Checker}\label{sec:checker}

\code{AdaptCert/Protocol.lean} defines a small domain-specific language (DSL) for two-stage
protocols over $m$ hypotheses, with all numbers in $\mathbb{Q}$. A protocol is a structural
description, with no self-declared validity flags:
\begin{itemize}
  \item a level $\alpha$;
  \item hypotheses, each with its \emph{stage-1 analysis cut-off}: prefixed (per-patient visit,
  prefixed event count) or determined after the interim decision;
  \item a closure specification: a multiplicity graph, an explicit list of intersection
  hypotheses with local weighted-Bonferroni weights, a co-primary claim (all hypotheses are
  rejected together iff every $p$-value is at most $\alpha$; \citealp{berger1982multiparameter}),
  closed Simes (\citealp{simes1986improved,hommel1988stagewise}, equivalent to Hommel's closed test
  for $m = 2$; valid under PRDS, \citealp{benjamini2001control}), or closed equicorrelated Dunnett
  \citep{dunnett1955multiple} with common correlation $\rho \in (0,1)$ and critical values $d_k$
  for $1 \le k \le m$;
  \item a combination rule: inverse normal with a weight specification, either a fixed
  \emph{information fraction} $t \in \mathbb{Q}$ (weights $\sqrt t, \sqrt{1-t}$, so equal weights
  $1/\sqrt2$ are $t = 1/2$ exactly) or a list of options chosen at the interim; or Bauer--K\"ohne
  Fisher with $(\alpha_1,\alpha_0,c)$ for $m = 1$;
  \item cohorts, the cohorts the interim decision reads, and the cohorts whose data enter the
  stage-2 statistics;
  \item a stage-2 statistic mode: disjoint cohorts (default), or stage-wise log-rank increments
  over all patients \citep{wassmer2006planning}, together with a declaration of whether the
  interim decision depends on the data only through the interim log-rank statistics;
  \item adaptation kinds (sample size, arm dropping, enrichment, a change of the allocation
  ratio or dose levels, reallocation of conditional error), and an interim efficacy stopping
  specification: none, an unposted/unspecified stop, or explicit two-stage group-sequential
  boundaries $(w, c_1, c_2)$ for each nonzero local weight $w$ assigned by a Bonferroni-like
  closure. Only reallocation of conditional error and interim efficacy stopping change the proof
  obligations; the other adaptation kinds are covered by the arbitrary interim rule.
\end{itemize}
The checker \code{checkProtocol} \emph{computes} its verdict directly from this structure. It
verifies graph certification, coverage and weight budgets across all $2^m - 1$ intersections,
cohort disjointness (or, for increments, a statistic-only interim decision with no reallocation
and inverse-normal combination), fixed combination weights, prefixed stage-1 cut-offs, the Fisher
budget, and any declared two-stage group-sequential boundaries. It returns a list of violations,
where the empty list means \code{CERTIFIED}. Each violation names the justifying Lean theorem and
its basis: a proved counterexample, an unmet sufficient condition of a soundness theorem, a
feature outside the formalized fragment, or an ill-formed specification. Each counterexample
proves that violating the condition can inflate the type~I error rate above $\alpha$.

The soundness theorems of this section combine into one guarantee.

\begin{theorem}[Protocol certification soundness]\label{thm:protocol}
Let $P$ be a protocol at level $\alpha$ with \code{checkProtocol}~$P = []$. All tests are
one-sided, with upper-tail $p$-values. For every realization
of $P$ admitted by its declared structure and satisfying the dependence premise of its closure
(none for weighted Bonferroni, graph and co-primary closures; PRDS for Simes; the equicorrelated
Gaussian bound for Dunnett), and for every set $I_0$ of true null hypotheses, the probability
that the certified rejection procedure rejects some $H_i$ with $i \in I_0$ is at most $\alpha$.
The certified procedure is the closed test with the declared local tests (with interim and final
boundaries if declared, and with adapted local tests if reallocation is declared), and for a graph
without reallocation or boundaries also its sequential shortcut, and for a co-primary claim with
boundaries the intersection--union procedure
(\code{protocol\_sound\_invNormal}, \code{protocol\_sound\_invNormal\_graph},
\code{protocol\_sound\_invNormal\_gs}, \code{protocol\_sound\_invNormal\_gs\_coPrimary},
\code{protocol\_sound\_invNormal\_simes},
\code{protocol\_sound\_invNormal\_dunnett}, \code{protocol\_sound\_fisher}).
\end{theorem}

\paragraph{Realizations are constrained by the protocol.} Each soundness theorem quantifies over
every statistical trial model (\emph{realization}) \code{InvNormalRealization P} (or
\code{FisherRealization P}) compatible with $P$. A realization consists of a stage-1 probability
space, an arbitrary measurable interim rule $d : \Omega_1 \to D$, and a kernel
$\nu : D \rightsquigarrow \Omega_2$ generating the unread stage-2 cohorts. It also supplies
design-indexed stage-1 statistics $Z_1 : D \to \Omega_1 \to \mathbb{R}^m$, stage-2 statistics
$Z_2 : D \to \Omega_1 \to \Omega_2 \to \mathbb{R}^m$ that may read stage-1 data, an interim
weight choice, and adapted local tests. Each declared field constrains the admissible realizations;
without a declaration, the realization is unconstrained in that respect, so the theorem must hold
in the worst case:
\begin{itemize}
  \item if the declared cohorts are disjoint, then for every fixed design $Z_2$ does not depend on
  the stage-1 data;
  \item in increments mode, $\Omega_1$ holds the complete follow-up of the patients the interim
  read, $Z_2$ may read it, and for every fixed design $\delta$ the increment $Z_{2,i}(\delta)$ is
  assumed $N(0,1)$ and independent of the vector of interim statistics (independent increments,
  \citealp{tsiatis1981asymptotic}; this law is a premise, not derived from a counting-process
  model); if the protocol declares a statistic-only decision, the interim rule factors as
  $d = g(Z_1)$ for a measurable function $g$;
  \item if the hypothesis's cut-off is prefixed, then $Z_1$ does not depend on the design;
  \item if the weight specification is fixed, then the weights are constant;
  \item the local test of an undeclared intersection is the whole sample space;
  \item a hypothesis whose arm is dropped at the interim gets combined $p$-value~$1$; the
  group-sequential and Dunnett routes instead use the combined statistic of every hypothesis, so
  there a dropped arm needs a stage-2 statistic with the null law (for instance an auxiliary
  $N(0,1)$ variable); the Simes route admits no dropped arm, because its PRDS premise requires
  exactly uniform true-null $p$-values, and the checker rejects a Simes closure with
  \code{drop\_arms} or \code{enrich} (\code{simes\_dropped\_arms\_unsupported});
  \item if the protocol declares reallocation, adapted local tests replace the pre-planned ones,
  subject to the interim conditional-error inequality (Fisher realizations have adapted tests with
  no such constraint).
\end{itemize}
In disjoint-cohort mode the null assumptions are stated per fixed design and only
\emph{marginally}: for a true null and a fixed design $\delta$, $Z_{1,i}(\delta) \sim N(0,1)$ under
$\mu_1$, and $Z_{2,i}(\delta) \sim N(0,1)$ under $\mu_1 \otimes \nu(\delta)$. A statistic computed
from reused patients satisfies the second but not its conditional version. Increments mode adds
the joint (product) law above, and the Simes and Dunnett closures add their dependence premises
(PRDS and an equicorrelated Gaussian maximum bound, respectively). Consequently, every component of the checker's specification is
consumed by the soundness proofs (\code{protocol\_sound\_invNormal},
\code{protocol\_sound\_fisher}), with three exceptions. Two are well-formedness conditions not
needed for the bound: $\alpha < 1$ and, in increments mode, that every cohort referenced is
declared (the increments proof uses the statistic-only decision instead of cohort membership).
The third restricts scope: an interim efficacy stop without explicit boundaries is outside the
theorems, and the check keeps it out. Explicit two-stage boundaries route the proof through
\code{protocol\_sound\_invNormal\_gs}; otherwise the only interim rejection the realizations
contain is the Bauer--K\"ohne rejection $p_1 \le \alpha_1$ of the Fisher test. Disjoint cohorts
turn the marginal null into the conditional law that
\code{invNormal\_law} needs. In increments mode the declared factorization $d = g(Z_1)$ does the
same job: partitioning by the (countably many) designs, \code{incr\_joint\_law} shows that the
interim statistic and the increment realized at the adaptively chosen design still have the
product law, so the combined statistic is exactly $N(0,1)$
(\code{pvalueWith\_superUniform\_incr}). Without the declaration the realization's $d$ stays
arbitrary and may read the interim patients' other data, the setting in which
\citet{bauer2004modification} and \citet{magirr2016sample} show inflation; the checker then
reports \code{increments\_decision\_reads\_data}. A prefixed cut-off makes the realized stage-1 statistic the
fixed-design one. Coverage makes the local test of the true-null intersection a weighted Bonferroni
test, whose budget gives the bound; a co-primary local test lies inside the Bonferroni test with
weight~1 on one of its hypotheses (\code{localTest\_subset\_bonf}), and with group-sequential
boundaries the co-primary ``all cross'' event lies inside the boundary-crossing local test of that
hypothesis (\code{protocol\_sound\_invNormal\_gs\_coPrimary}). Declared reallocation routes the proof through
\code{adaptive\_graph\_fwer\_le}, with the conditional error budget computed from the pre-planned
design. Weighted Bonferroni and co-primary tests require no restriction on dependence across
hypotheses. Closed Simes requires PRDS for the
combined $p$-values of the true nulls. The formal condition \code{PRDS} divides by the thresholds
$u, v$ rather than by $P(q_j \le u)$; with $E$ the whole space and $v = 1$ it gives
$P(q_j \le u) \ge u$ for $p$-values in $[0,1]$, so a valid true-null $p$-value satisfies it only
if it is exactly uniform; for such $p$-values it follows from the usual condition
\citep{benjamini2001control}. Closed Dunnett requires the stated
equicorrelated Gaussian bound for the maximum of the true-null statistics
(\code{EquicorrelatedDunnett}). This premise carries the whole distributional content of the
Dunnett route: it is stated for the adaptively realized combined $z$-statistics, so it presumes
the same correlation $\rho$ in both stages (an unchanged allocation ratio) and known variances
(normal rather than Dunnett's multivariate $t$), and \code{protocol\_sound\_invNormal\_dunnett}
does not use the information-flow or cut-off checks.

\paragraph{When the graphical shortcut is covered.}
For an inverse-normal test using ordinary combined $p$-values on a certified graph without
reallocation, \code{protocol\_sound\_invNormal\_graph} covers every valid rejection order.
With reallocation the guarantee is for closed testing with the adapted local tests.
With explicit group-sequential boundaries, \code{protocol\_sound\_invNormal\_gs} instead bounds
the closed procedure whose local tests use interim or final boundary crossings. The graph supplies
intersection weights, but the ordinary shortcut theorem does not establish equivalence to a
sequential graphical algorithm using those boundaries.

\paragraph{The checks are not redundant.} For the information-flow and cut-off checks we prove,
inside the same DSL, that neither can be dropped. \code{flow\_check\_necessary} exhibits a Fisher protocol
whose \emph{only} violation is \code{info\_leak} and a realization of it, with a marginally uniform
stage-2 $p$-value, whose type~I error is at least $0.09 > \alpha = 0.05$.
\code{cutoff\_check\_necessary} does the same for a design-dependent stage-1 cut-off, with error
$0.06 > 0.05$. For data-dependent weights and an over-budget intersection test, the justification
is the general counterexamples of Section~\ref{sec:lean}; protocol-level counterparts are left to
future work. A missing intersection test is reported as an unmet condition of the soundness
theorem.

\paragraph{Exact rational arithmetic for transcendental and Gaussian budgets.} Three checks involve
transcendental or Gaussian integrals that the checker must decide over $\mathbb{Q}$:
\begin{enumerate}
  \item \emph{Bauer--K\"ohne logarithm.} We use a proved upper bound $\code{logUpper}(x)$, combining
  range reduction by powers of two, $\log 2 \le 0.6931471808$, and Tops\o{}e's inequality
  $\log(1+u) \le u(6+u)/(6+4u)$ for $u \ge 0$ (\code{log\_one\_add\_le\_topsoe}). For
  $x = \alpha_0/\alpha_1$ with $2^k \le x < 2^{k+1}$ the bound exceeds $\log x$ by at most
  $0.7 - \log 2 + k(0.6931471808 - \log 2)$, which is below $0.0069$ whenever $x < 2^{100000}$.
  For the classic design ($\alpha=0.05$, $\alpha_1=0.0233$, $\alpha_0=0.5$, $c=0.0087$) the log
  gap is $2.1\times10^{-4}$, so the checked level $0.049977$ exceeds the exact $0.049976$ by
  $c \cdot 2.1\times10^{-4} \approx 1.9\times10^{-6}$.
  \item \emph{Two-stage group-sequential bivariate normal bound.} For explicit boundaries
  $(c_1, c_2)$ at information fraction $t \in (0, 1)$, \code{GroupSeq.gs\_prob\_le\_gsUpperBound}
  proves $P(Z_1 \ge c_1 \lor \sqrt{t}\,Z_1 + \sqrt{1-t}\,Z_2 \ge c_2) \le
  \code{gsUpperBound}(t, c_1, c_2)$. The bound is computed in exact fixed-point arithmetic at
  scale $10^{12}$, combining a 12-term alternating Taylor bound on $\exp(-u)$, Hermite--Hadamard
  trapezoid (convex on $|x|\ge 1$) and midpoint (concave on $|x|\le 1$) quadrature of the standard
  normal density, Mills' ratio tail bounds, and a 6,000-step backward sweep over $[c_1, c_1 + 3]$.
  On Vonoprazan-3002 ($t=1/2$, $c_1=2.96259$, $c_2=1.96860$), \code{gsUpperBound} returns
  $0.024999945 \le 0.025$ against the exact $0.024999749$ (excess $1.96 \times 10^{-7}$).
  \item \emph{Equicorrelated Dunnett integral.} For correlation $\rho \in (0, 1)$, intersection
  size $k$, and critical value $d_k > 0$, \code{Dunnett.dunnett\_integral\_le\_upper} proves
  $P(\max_{j \in J} Z_j \ge d_k) \le \code{dunnettUpperBound}(k, \rho, d_k)$ via a 2,400-step
  forward quadrature sweep over $[-6, 6]$, with the tails beyond $\pm 6$ bounded by Mills' ratio
  (excess $\approx 1.1 \times 10^{-4}$).
\end{enumerate}

\paragraph{Assumption reporting.} The command-line interface (CLI) attaches to every
\code{CERTIFIED} verdict the list of
theorems used, the realization assumptions above, and the out-of-scope items (operational bias,
model misspecification, missing data, analysis software correctness). For an increments design
the list contains \code{independent\_increments} (asymptotic, assumed exact) and
\code{decision\_uses\_only\_interim\_statistics}: the condition of \citet{magirr2016sample}, which
the checker cannot verify and therefore states. For non-Bonferroni closures, the list explicitly
adds \code{prds\_dependence} (for Simes/Hommel) or \code{equicorrelated\_dunnett} (for Dunnett),
so dependence assumptions are never silent. Every list also names the declarations the checker
trusts but cannot audit: \code{declared\_adaptations} (an interim reallocation is declared, and
an absent interim efficacy stop means no interim rejection), \code{one\_sided\_tests}, and the
dropped-arm convention \code{dropped\_arms}. This is the auditable half
of our thesis in executable form (Figure~\ref{fig:arch}).

\begin{figure}[!tbp]
\centering
\begin{tikzpicture}[
  node distance=8mm and 9mm,
  box/.style={draw, rounded corners, align=center, font=\small, inner sep=5pt},
  >=Stealth
]
  \node[box, text width=3.1cm] (proto) {\textbf{Protocol JSON}\\cohorts, cut-offs,\\weights, closure};
  \node[box, right=of proto, text width=3.2cm] (chk) {\textbf{\code{adaptcert-check}}\\Lean~4 verified\\structural checker};
  \node[box, above right=-1mm and 10mm of chk, text width=5.0cm, fill=green!5] (cert)
    {\textbf{\code{CERTIFIED}}\\Proved: procedure \& FWER $\le \alpha$\\Assumed: \mbox{\code{declared\_*}}, null laws\\Out of scope: bias, missing data, code};
  \node[box, below right=-1mm and 10mm of chk, text width=5.0cm, fill=red!5] (rej)
    {\textbf{\code{REJECTED}}\\Specific structural violation(s)\\+ justifying Lean theorem};
  \draw[->] (proto) -- (chk);
  \draw[->] (chk.east) -- ++(4mm,0) |- (cert.west);
  \draw[->] (chk.east) -- ++(4mm,0) |- (rej.west);
\end{tikzpicture}
\caption{Architecture and trust boundary of \code{adaptcert-check}.}\label{fig:arch}
\end{figure}

\paragraph{What Lean contributes.} A careful human reviewer or an unverified script implementing
the same structural rules could also flag an overlapping cohort or a data-dependent weight once a
protocol is encoded. Lean's role is threefold: (i) the soundness proofs determine exactly which
structural fields must be checked, and \code{flow\_check\_necessary} and
\code{cutoff\_check\_necessary} prove that the information-flow and cut-off checks are not
redundant; (ii) a \code{CERTIFIED} verdict is backed
by a machine-checked theorem for the specified rejection procedure, every null configuration
and every admitted realization; and (iii) the theorem states its assumptions through the
realization structure and any additional hypotheses, including dependence conditions.
Two links are not verified: the
CLI's prose list of assumptions and theorem names is maintained by hand against those fields, and
the JSON front end that builds a \code{Protocol} is ordinary code. It rejects unknown tags,
out-of-range or repeated indices, mismatched lengths and wrongly typed fields rather than
substituting defaults, but this validation is not proved. Assumptions about whether a real trial
fits the model, such as the pimodivir premise that the null laws hold given the realized interim
enrollment, are not realization fields and are not reported by the checker; we state them per
trial in Section~\ref{sec:eval}.

\section{Evaluation}\label{sec:eval}

\subsection{Published trials}

Real trials enter the evaluation from three pools. Three are canonical examples discussed in the
methodological literature (MACiTEPH, TAPPAS, VALOR). The others come from two reproducible screens
of protocol and SAP documents posted on ClinicalTrials.gov, both run on 18 December 2026: a primary
registry screen (\code{examples/screen/screen\_ctgov.py}) and a complementary screen combining broader
registry queries with a EuropePMC/PubMed literature sweep (\code{examples/screen/screen\_expand.py}).
All scripts, candidate lists with matching passages, and per-candidate decisions are in
\code{examples/screen/}. Table~\ref{tab:screen} gives the count after each stage.

In the \emph{primary screen}, we filter in five stages:
\begin{enumerate}
  \item \emph{Registry search.} Eight queries of the ClinicalTrials.gov API over all registry
  fields: sample size re-estimation, adaptive seamless, adaptive enrichment, inverse normal,
  combination test, two-stage adaptive, promising zone, interim treatment selection. Each is
  restricted to studies with a posted protocol or SAP, and all result pages are retrieved. The
  words of a query need not be adjacent, so this stage is a coarse pre-filter: ``combination test''
  alone returns 3,720 studies, mostly of combination therapies. Registry records rarely name the
  analysis method, so a narrower query would miss trials whose method appears only in the documents.
  \item \emph{Phase.} The study's phase list contains Phase~2 or Phase~3; Phase~1/2 and Phase~2/3
  studies are kept. This excludes 1,262 studies without an applicable phase, 337 Phase~1, 239
  Phase~4, 179 with no phase given, and 31 early Phase~1 studies.
  \item \emph{Documents.} Every posted document flagged as a protocol or SAP is downloaded and its
  text extracted; informed-consent forms are excluded. The 64 scanned documents without a text
  layer are read by optical character recognition (OCR). No download failed.
  \item \emph{Full text.} Some document matches, case-insensitively, the name of a combination-test
  or conditional-error method: inverse normal, combination test or function, Bauer--K\"ohne,
  Lehmacher, Cui--Hung--Wang, conditional error, M\"uller--Sch\"afer, Jenkins--Stone--Jennison,
  promising zone. Author-name patterns require two of the names, so a reference to any author named
  Jenkins does not match.
  \item \emph{Manual review.} We read every match in context and keep a study when the method is
  part of the trial's own design or analysis, in the current or an earlier version of its
  documents. We exclude studies that cite the method only in the reference list (4), define it
  only in an abbreviation list (1), or use the phrase for something else (2: an HIV
  antigen/antibody ``combination test'', and an inverse normal distribution function in a
  psychophysics score). One further study is a duplicate registration: NCT06956170 is the Japanese
  cohort of DREAMM-8 and posts the same protocol.
\end{enumerate}

Because registry records often omit adaptive-method keywords, we ran a \emph{complementary screen}
(\code{screen\_expand.py}) to recover trials missed by the eight primary queries. The first pool
used seven broader ClinicalTrials.gov queries (``adaptive design'', ``sample size reassessment'',
``sample size adjustment'', ``unblinded interim'', ``conditional power'', ``seamless'',
``Bauer''), yielding 380 unique studies and 152 Phase~2/3 trials with posted protocol or SAP PDFs.
The second pool used two EuropePMC literature queries pairing adaptive-method names with trial
identifiers (359 unique papers, from which 332 unique NCT numbers were extracted via EuropePMC
metadata and PubMed XML). Of those 332 trials, 98 had posted Phase~2/3 protocol or SAP PDFs on
ClinicalTrials.gov, 166 had no posted PDFs (cataloged in \code{expand\_lit\_papers.csv}), and one
had no registry record. The two pools contain 245 Phase~2/3 studies with posted documents. We
excluded the 79 of them already examined in the primary screen (listed in
\code{primary\_studies.csv}), so the two screens cover disjoint sets of studies and documents.
This left 166 new studies and 273 posted documents (zero download failures; seven scanned
documents without a text layer were read by OCR). Applying the same full-text method matcher
yielded 18 new candidates. Manual review confirmed 16 new adaptive trials (14 via the EuropePMC
sweep, including one also matched by the broader registry queries, and two via the broader
registry queries alone, one found through OCR), along with one trial already in the literature
pool (TAPPAS, NCT02979899) and one open-label extension of a matched trial (NCT03870880,
extending PRISMA-3).

\begin{table}[!tbp]
\centering\small
\begin{tabular}{@{}lrr@{}}
\toprule
Stage & Studies & Documents \\
\midrule
\multicolumn{3}{@{}l}{\emph{Primary ClinicalTrials.gov screen (\code{screen\_ctgov.py})}} \\
Registry search, posted protocol or SAP & 3,939 & \\
Phase~2 or~3 & 1,891 & 2,870 \\
Full-text match of a named method & 33 & \\
Method used in the trial's own design & 25 & \\
\quad encodable in the DSL (Table~\ref{tab:real}) & 8 & \\
\quad not representable (Section~\ref{sec:eval-unrep}) & 17 & \\
\midrule
\multicolumn{3}{@{}l}{\emph{Complementary broad-registry \& EuropePMC screen (\code{screen\_expand.py})}} \\
Broader CT.gov queries (7 terms; Phase~2/3 with PDFs) & 152 & \\
EuropePMC/PubMed sweep (359 papers $\to$ 332 NCTs; Phase~2/3 with PDFs) & 98 & \\
Phase~2/3 studies with documents, both pools & 245 & \\
\quad already examined by the primary screen & 79 & \\
New Phase~2/3 studies & 166 & 273 \\
New full-text match of a named method & 18 & \\
New adaptive trials (14 via EuropePMC, 2 broad CT.gov only) & 16 & \\
\quad encoded in the DSL (Table~\ref{tab:real}) & 6 & \\
\quad unencoded / outside the DSL (Section~\ref{sec:eval-unrep}) & 10 & \\
\midrule
\textbf{Combined screened totals (disjoint)} & \textbf{2,057} & \textbf{\screenDocs} \\
\quad confirmed adaptive trials (encoded / unencoded) & \textbf{41} (14 / 27) & \\
\bottomrule
\end{tabular}
\caption{The two ClinicalTrials.gov and EuropePMC/PubMed screens. Another 166 Phase~2/3 trials
identified in the EuropePMC sweep had no posted protocol or SAP PDF on ClinicalTrials.gov.}\label{tab:screen}
\end{table}

We read all 25 primary-screen trials and all 16 complementary-screen trials in full. Fourteen are
encoded (Table~\ref{tab:real}); the remaining 27 are discussed in Section~\ref{sec:eval-unrep}.
With two of the three literature trials (TAPPAS is outside the DSL) this gives 16 trials and 17
encodings, because MACiTEPH is encoded twice (primary hypothesis; full hierarchy).
Each encoding file cites the source passage, by section or page, for every parameter taken from
the documents. It also flags every parameter that is transferred between document versions
(A DUE), omitted from public documents without affecting the verdict (pimodivir's $N_1$), or
converted from a two-sided to a one-sided level.

\paragraph{Two kinds of certificate.} A \code{CERTIFIED} verdict is a theorem about the encoded
procedure; how closely that procedure matches the trial differs. We call a certificate
\emph{direct} when the encoding covers the claimed multiplicity family, every parameter is stated
in the posted documents or irrelevant to the verdict, and the model's null laws suffice; otherwise
it is \emph{conditional}. Seven of the 12 are conditional ($^{\dagger}$ in Table~\ref{tab:real}):
A DUE uses reconstructed boundaries; pimodivir FLZ3002, Vedolizumab-3034 and Vonoprazan-3002
need null laws conditional on realized interim counts, and Vonoprazan-3002 also recomputes its
boundaries at the realized information fraction; EASE switches between two final tests;
TRANSFORM-1 covers only part of the gatekeeping procedure; and PRISMA-3 replaces a two-sided
Hommel analysis by one-sided closed Simes. The remaining five are direct for the endpoints
indicated.

{\small
\begin{longtable}{@{}>{\raggedright\arraybackslash}p{3.4cm}>{\raggedright\arraybackslash}p{4.2cm}l>{\raggedright\arraybackslash}p{5.5cm}@{}}
\caption{Real adaptive trials (top: literature; middle: primary screen; bottom: complementary
screen). Abbreviations: SSR, sample-size re-estimation; NI, noninferiority; CHW, Cui--Hung--Wang;
HSD, Hwang--Shih--DeCani; OBF, O'Brien--Fleming; GS, group-sequential; PK, pharmacokinetic; $t$,
information fraction.
$^{\dagger}$Conditional certificate: reconstructed, subject to an additional premise, or limited
in scope as described in the text.
\code{REJECTED} identifies what the posted documents lack for certification within the DSL's
model.}\label{tab:real}\\
\toprule
Trial & Design & Verdict & Reason \\
\midrule
\endfirsthead
\toprule
Trial & Design & Verdict & Reason \\
\midrule
\endhead
MACiTEPH, primary \citep{maciteph2020protocol} & Inverse normal, equal weights $\sqrt{0.5}$; unblinded SSR; patient-wise groups & \code{CERTIFIED} & Disjoint cohorts by construction; per-patient Week-28 cut-off; $t = 1/2$ \\
MACiTEPH, hierarchy & Primary plus six fixed-sequence secondaries & \code{REJECTED} & Key secondary (time to clinical worsening) followed until the last participant completes Week~28, which depends on the interim SSR \\
VALOR \citep{ravandi2015valor} & Promising-zone SSR, weighted stage-wise log-rank, $t = 187/375$ & \code{REJECTED} & Increments with a statistic-only decision pass; the interim could also stop for efficacy (boundary not public) \\
\midrule
ADHAND \citep{adhand2024protocol} & Unblinded SSR; inverse normal, ``predefined equal weights''; interim cohort by randomization date & \code{CERTIFIED} & Disjoint cohorts; per-patient Week-16 cut-off; $t = 1/2$ \\
WILLOW, cohort~B \citep{willow2024protocol} & Dose and ratio adaptation, SSR; Lehmacher weights $\sqrt{60/340}$ & \code{CERTIFIED} & Part~1/Part~2 split; $t = 3/17$ \\
Pimodivir FLZ3002$^{\dagger}$ \citep{pimodivir2020flz3002sap} & SSR; inverse normal with $w_1 = \sqrt{N_1/720}$, $N_1$ the enrollment at the interim; three-endpoint hierarchy & \code{CERTIFIED} & Pre-/post-interim split by randomization date; 28-day windows; fixed-sequence graph; $t = N_1/720$ taken as fixed \\
A DUE$^{\dagger}$ \citep{adue2022protocol} & Two co-primary comparisons, SSR, population-wise split, HSD ($\gamma=-2$) interim stop & \code{CERTIFIED} & Co-primary closure; SAP-tabulated boundaries ($c_1=2.460657$, $c_2=2.026$, computed for $t=26/51$) checked at Protocol v7 $t=10/17$: $0.02442 \le 0.025$ \\
Vonoprazan-3002$^{\dagger}$ \citep{vonoprazan2020protocol} & SSR; Cui--Hung--Wang test; NI then superiority; OBF interim stop & \code{CERTIFIED} & Hierarchy and verified bivariate normal bound at the planned $t=1/2$ ($c_1=2.96259$, $c_2=1.96860$: $0.02499995 \le 0.025$); SAP recomputes both at the observed $t$ \\
CanStem303C \citep{canstem303c2020sap} & Enrichment and event increase; stage-wise log-rank increments & \code{REJECTED} & Event-count rule ``may also consider other factors'': decision not statistic-only \\
NAVIGATE \citep{navigate2024protocol} & Seamless 2b/3, dose selection & \code{REJECTED} & Intersection test, weights and level redacted in the posted protocol \\
IMPACT (hCT-MSC) \citep{hctmsc2023protocol} & SSR; inverse normal with $w_i = \sqrt{n_i/(n_1+n_2)}$ & \code{REJECTED} & Weights depend on the re-estimated stage-2 sample size $n_2$ as written \\
\midrule
FARES-II \citep{fares2_2024sap} & Unblinded SSR; inverse normal, equal weights $\sqrt{0.5}$; NI then superiority & \code{CERTIFIED} & Disjoint cohorts; fixed per-patient cut-off; no interim efficacy stop; fixed-sequence graph; $t = 1/2$ \\
ALXN1210-PNH-303 \citep{alxn1210_2023sap} & Promising-zone SSR; CHW prespecified weights ($t = 17/35$); Day~71 PK NI & \code{CERTIFIED} & Disjoint cohorts; Day~71 cut-off; no interim efficacy stop; $\alpha = 0.05$ \\
Vedolizumab-3034$^{\dagger}$ \citep{vedolizumab3034_2020sap} & Promising-zone SSR and endpoint selection; CHW weights & \code{CERTIFIED} & One-sided Holm closure at fixed $t$; selected endpoint tested first in SAP \\
EASE$^{\dagger}$ \citep{ease2020sap} & Promising-zone SSR; CHW fixed weights if the sample size is increased, CMH otherwise; Day~45 wound closure & \code{CERTIFIED} & Disjoint cohorts; Day~45 cut-off; no interim efficacy stop; two-sided 5\% as one-sided 2.5\%; CHW test on both branches \\
PRISMA-3$^{\dagger}$ \citep{prisma3_2019sap} & Unblinded SSR; CHW equal weights; two doses vs placebo & \code{CERTIFIED} & One-sided closed Simes under PRDS, not the two-sided SAP procedure \\
TRANSFORM-1$^{\dagger}$ \citep{transform1_2017sap} & Unblinded SSR; CHW equal weights ($t = 1/2$); truncated fixed-sequence gatekeeping & \code{CERTIFIED} & Disjoint cohorts; Day~28 cut-off; exact 15-intersection explicit closure of the first two families ($\gamma = 17/20$) \\
\bottomrule
\end{longtable}}

\paragraph{MACiTEPH (NCT04271475).} The protocol (Amendment~4) specifies an unblinded interim at
information fraction $72/144 = 0.5$ for futility and sample-size re-estimation up to 230
participants. Stage-wise statistics are combined ``using the inverse normal combination method
\dots\ with equal weights'' $\sqrt{0.5}$. Parametrizing the DSL by the rational information
fraction $t = 1/2$ represents these irrational weights exactly. Group~1 consists of all
participants who provided data for the interim, including ongoing participants with partial data.
Group~2 consists of the others, ``irrespective of whether they were enrolled before or after the
interim analysis''. This is exactly the cohort disjointness the checker computes, and the primary
hypothesis is certified. The key secondary endpoint, however, is time to clinical worsening ``up
to EODBT'' (end of double-blind treatment), and for every participant ``EODBT will occur when the
last participant completed Week
28''. The follow-up of group~1 for this endpoint therefore ends at a time determined by the
interim sample-size decision. This is the ``patient-wise separation without pre-fixed end of
first-stage follow-up'' that \citet{magirr2016sample} show can inflate the type~I error. The
checker rejects the full hierarchical family with \code{stage1\_cutoff\_design\_dependent} on that
hypothesis. The protocol defers further multiplicity details to a non-public SAP, which may
resolve the issue; the verdict is that the public protocol does not establish FWER control for
the secondary family.

\paragraph{TAPPAS (NCT02979899).} Cohort~1 is ``pre-specified'' to be ``followed until 60
events''. The interim on cohort~1 assigns one of four zones that change only cohort~2, and the
analysis uses the patient-wise method of \citet{jenkins2011adaptive}, so the data flow and the
stage-1 cut-off meet the checker's conditions. The posted protocol \citep{tappas2018protocol}
defers the intersection test
of the full population and the cutaneous subgroup to the SAP, but the supplement of the design
paper \citep[S2.2]{mehta2019tappas} states it: the intersection is tested by combining the
Simes-adjusted $p$-value of each cohort with the inverse normal method, and after enrichment the
cohort-2 part of that test is the subgroup $p$-value. This stage-wise intersection combination is
outside the DSL (Section~\ref{sec:eval-unrep}), so we do not encode TAPPAS.

\paragraph{VALOR (NCT01191801).} The trial report combines ``the independent statistic at stage~1
\dots\ with its independent increment at stage~2 \dots\ using prespecified weights of
$\sqrt{187/375}$'' \citep{ravandi2015valor}, so $t = 187/375$. The second-stage increment contains
deaths of patients randomized before the interim, whose data the interim read; as disjoint
cohorts this is an \code{info\_leak}. Declared as log-rank increments, it passes the data-flow
check, because the decision is declared statistic-only: per \citet{magirr2016sample}, ``upon
observing a promising hazard ratio after 173 events, the total required number of events was
increased to 562'', and validity ``relies on the second-stage sample size being a function of the
interim hazard ratio''. A certificate would list this declaration as the assumption
\code{decision\_uses\_only\_interim\_statistics}. VALOR is nevertheless not certified: at the
interim ``the DSMB [data and safety monitoring board] could recommend: 1) study termination based
on efficacy or futility''
\citep{ravandi2015valor}. That is an interim rejection region whose boundary the public documents
do not give and which our two-stage model does not include. The checker reports
\code{interim\_efficacy\_stop\_unsupported}.

\paragraph{Screened trials: certified.}

ADHAND (NCT05958407) splits stage~1 and stage~2 by date. Stage~1 is ``the subjects randomized 16
weeks prior to the cut-off date for interim analysis'' and stage~2 is ``the subjects randomized
afterwards''. Its weights are ``predefined equal weights of $w_1 = w_2 = \sqrt{0.5}$''. The checker
certifies the primary hypothesis. Figure~\ref{fig:adhand} shows the whole path from these
sentences to the verdict.

\begin{figure}[!tbp]
\centering\small
\begin{tabular}{@{}>{\raggedright\arraybackslash}p{4.3cm}>{\raggedright\arraybackslash}p{5.2cm}>{\raggedright\arraybackslash}p{5.3cm}@{}}
\toprule
Protocol text & Encoded field & Checker output \\
\midrule
``randomized 16 weeks prior to the cut-off date'' / ``randomized afterwards'' &
\code{interim\_reads}: \code{[interim\_cohort]}; \code{stage2\_uses}: \code{[randomised\_afterwards]} &
\code{verdict}: \code{CERTIFIED} \\
IGA-AHE 0/1 at Week~16 & \code{stage1\_cutoff}: \code{prefixed} &
\code{proved}: \code{checkProtocol\_eq\_nil\_iff}, \code{protocol\_sound\_invNormal}, \code{invNormal\_law}, \code{flow\_map\_eq}, \dots \\
``predefined equal weights of $w_1 = w_2 = \sqrt{0.5}$'' &
\code{weights}: \code{fixed}, $t = 1/2$ &
\code{assumptions}: \code{declared\_dataflow}, \code{cohort\_independence}, \code{interim\_rule\_measurable}, \code{stage1\_null\_normal}, \code{stage2\_null\_marginal} \\
one-sided 2.5\%; unblinded SSR & $\alpha = 1/40$; \code{adaptations}: \code{[sample\_size]} &
\code{out\_of\_scope}: operational bias, model misspecification, missing data, analysis software \\
\bottomrule
\end{tabular}
\caption{A worked certificate (ADHAND, abridged from \code{examples/protocols/real07-adhand.json}
and the checker's JSON output). The proved theorems bound the type~I error of the encoded
procedure; the assumptions and out-of-scope items are where the remaining uncertainty of the
claim lies.}\label{fig:adhand}
\end{figure}

WILLOW cohort~B (NCT05162586) combines a Part~1 and a Part~2 statistic with
$\omega_1 = \sqrt{60}/\sqrt{340}$, i.e.\ $t = 3/17$. This is certified despite the interim adapting
the dose levels, the randomization ratio and the sample size. These are declared as
\code{allocation\_ratio}, \code{drop\_arms} and \code{sample\_size}, all covered by the arbitrary
interim rule. WILLOW does not reallocate conditional error, so its certificate does not rest on the
interim conditional-error assumption. The stage weights of both trials are
irrational, so neither is expressible as a rational pair $(w_1, w_2)$, but both are exact in the
$t$ parametrization.

Pimodivir FLZ3002 (NCT03381196) combines a ``pre interim'' and a ``post interim'' $p$-value, the
categories split by randomization ``before or on February 28, 2020'', with weights
$\sqrt{N_1/N}$, $N = 720$, where $N_1$ is the enrollment at the interim, set by the calendar
cut-off and not by outcomes. The interim may only re-estimate the sample size or stop for
futility. The primary endpoint and two secondaries are tested in a fixed sequence
\citep{westfall2001optimally} over a fixed
28-day window per patient, so the checker certifies the whole hierarchy. The realized $N_1$ is not
public; the checker's verdict is the same for every $t$. Lean proves the bound for a fixed $t$.
Applying it to the realized $t = N_1/720$ needs one premise outside the model: conditionally on
$N_1$, the stage-wise statistics keep their null laws. A calendar and enrollment cut-off makes
this plausible but does not guarantee it, since recruitment and patient mix can change over the
season. Under that premise the fixed-$t$ bound holds conditionally on $N_1$ and integrates over
it, so the certificate is for the fixed-information-fraction representation of the trial.

From the complementary screen, six further trials are certified. FARES-II / LEX-211
(NCT05523297) combines disjoint stage-1 and stage-2 cohorts with an equal-weight inverse-normal
statistic ($t = 1/2$) for unblinded sample-size re-estimation and futility, explicitly forbids
stopping for efficacy at the interim (SAP \S7.4), and tests noninferiority followed by superiority
in a fixed sequence at one-sided $\alpha = 0.025$ (SAP \S10.2). ALXN1210-PNH-303 (NCT03748823)
tests Day~71 pharmacokinetic noninferiority at one-sided $\alpha = 0.05$ using Cui--Hung--Wang
prespecified weights from the planned stage-1/stage-2 sample sizes ($51/105 = 17/35$) with
promising-zone sample-size re-estimation \citep{mehta2011adaptive}, futility, and no interim
efficacy stop.

\paragraph{Two-sided levels.}
The checker uses the upper tail of a signed combined statistic. For a single hypothesis, a
two-sided test at $5\%$ claims efficacy only when the two-sided $p$-value is below $0.05$ and the
effect favors treatment, which is the upper-tail test at $2.5\%$; the rate of false efficacy
claims is the same, so we encode such levels as one-sided. The equivalence can fail when
two-sided $p$-values feed a multiplicity procedure: an extreme result in the harmful direction
can then reject an intersection hypothesis and release another hypothesis for testing.

Vedolizumab-3034 (NCT03234907) selects between enhanced clinical response and clinical remission
at Week~10. The SAP (pp.~31--32) applies two-sided thresholds of $0.025$ for the intersection and
$0.05$ for each endpoint to signed Cui--Hung--Wang statistics, so its rejections are directional
and equal upper-tail tests at $0.0125$ and $0.025$. The SAP also requires success
on the selected primary endpoint before testing the other, which can only remove rejections
from this Holm closure \citep{holm1979simple}. We encode $t=1/2$; the SAP uses actual interim
allocation counts relative
to the planned sample size. Applying the fixed-$t$ result to a random fraction requires the
null model to hold conditional on those counts.

EASE (NCT03068780) tests a single primary hypothesis, wound closure by Day~45, at two-sided
$5\%$, with an interim at about half the patients (SAP \S\S9.2--9.3, 11); its efficacy claim is
therefore the upper-tail test at $0.025$. Its Cui--Hung--Wang weights are fixed in advance; we
encode $t = 1/2$, and the verdict is the same for every fixed $t$. The certificate is direct for
the primary endpoint; the key-secondary hierarchy is not encoded.

PRISMA-3 (NCT03160521) compares two risperidone doses with placebo at Day~85. The SAP
(\S8.1.1, pp.~51--52) applies Hommel's adjustment to two-sided combined $p$-values at $5\%$.
For two hypotheses Hommel equals closed Simes \emph{on the same input $p$-values}. Our encoding
instead applies closed Simes to upper-tail $p$-values at $0.025$. An extreme result in the
opposite direction can change the intersection decision in the SAP but not in this encoding.
\code{protocol\_sound\_invNormal\_simes} assumes PRDS for the combined true-null $p$-values.
Within the model, PRDS holds whenever the interim changes the sample size without altering the
allocation ratio. In each stage, the two dose-versus-placebo statistics then share the placebo arm
with the same positive correlation regardless of stage-2 size, so the combined pair is bivariate
normal with nonnegative correlation, which satisfies PRDS for one-sided $p$-values
\citep{benjamini2001control}. The premises are thus the normal approximation and an unchanged
allocation ratio, and the certificate applies to this one-sided model.

\paragraph{Partial gatekeeping family.}
TRANSFORM-1 (NCT02417064, esketamine in treatment-resistant depression) combines equal-weight
inverse-normal tests ($t = 1/2$) over disjoint stages with a truncated fixed-sequence gatekeeping
\citep{dmitrienko2008general}
procedure ($\gamma = 17/20$; SAP \S5.1.2). We encode the exact 15-intersection weighted-Bonferroni
closure of the first two families (4 hypotheses), and the certificate covers only this
sub-family; the later families of the gatekeeping procedure are not encoded.

\paragraph{Two-stage group-sequential stopping.}
For the following two trials, \code{protocol\_sound\_invNormal\_gs} certifies closed testing
with the encoded boundary pairs. In particular, the hierarchy for Vonoprazan-3002 specifies local
tests, not a verified graphical shortcut across looks.
\textbf{Vonoprazan-3002} (NCT04198363) combines Cui--Hung--Wang stage-wise statistics ($t = 1/2$)
with hierarchical noninferiority-then-superiority testing and O'Brien--Fleming boundaries
\citep{obrien1979multiple}
$c_1 = 2.96259$, $c_2 = 1.96860$ (SAP \S6.0); our verified bivariate normal bound gives
$0.02499995 \le 0.025$. These are the planned values: the SAP (\S\S7.8.1, 7.10) determines the
actual critical values and Cui--Hung--Wang weights from the observed stage-1 information fraction.
The certificate is therefore conditional. At another realized fraction, the recomputed boundaries
need their own check, which the checker performs once they are known, and, as for pimodivir, the
null laws must hold given the realized stage-1 count.
\textbf{A DUE} (NCT03904693) declares fixed-dose combination (FDC) superiority ``only if both
tests are statistically significant'' (\code{co\_primary} closure) and allows interim efficacy
stopping with a Hwang--Shih--DeCani ($\gamma = -2$) spending function \citep{hwang1990group}. SAP
Attachment~3 tabulates
the boundaries $c_1 = 2.460657$, $c_2 = 2.026$ for its worked-example fraction $t = 26/51$, while
Protocol v7 later plans $t = 100/170 = 10/17$. The certificate is for the tabulated boundaries
applied at $t = 10/17$, where the verified bound gives $0.02442 \le 0.025$. It is conditional:
recomputing the spending function at $t = 10/17$ gives different boundaries ($c_1 \approx 2.3749$,
$c_2 \approx 2.0379$), whose exact level equals $0.025$ and would require conservative rounding to
clear positive quadrature slack. At the SAP's own $t = 26/51$, \code{adaptcert-check} reports
\code{gs\_boundary\_exceeds\_alpha}, and floating-point evaluation gives the exact level
$0.0250039$, an excess of $3.9 \times 10^{-6}$ caused by rounding $c_2$ to three decimals.

\paragraph{Screened trials: not certifiable from the public documents.}
\begin{itemize}
  \item \textbf{CanStem303C} (NCT02753127). It obtains stage-wise $p$-values ``from the increments
  of the log-rank test statistics''. The interim may restrict the trial to the pSTAT3(+)
  subpopulation by that population's hazard ratio, and the event-count rule ``may also consider
  other factors including potential clinical benefits and operational feasibility'' (Protocol
  Amendment~7.0, \S13.5). The decision therefore cannot be declared statistic-only, and the checker
  rejects with \code{increments\_decision\_reads\_data}, the situation in which independent
  increments no longer guarantee the level \citep{bauer2004modification,magirr2016sample}.
  \item \textbf{IMPACT} (NCT04089579). It writes its inverse-normal weights as
  $w_i = \sqrt{n_i/(n_1+n_2)}$, where $n_2$ is the quantity its sample-size re-estimation chooses.
  As written, the weights are data dependent. The protocol's own conditional error function uses
  equal weights, and the two are not reconciled in the document. A prespecified $t$ would be
  certified.
  \item \textbf{NAVIGATE} (NCT04365868). The posted protocol redacts the level, the information
  fraction and the intersection test. The rejection names the missing intersection, and adding any
  Bonferroni intersection test certifies it. A later SAP replaced the seamless design after FDA
  feedback.
\end{itemize}

\paragraph{What the rejections show.} The five rejections are of two kinds. Two report
information missing from the public documents: the level, information fraction and intersection
test of NAVIGATE, and the interim efficacy boundary of VALOR (once stated, that boundary would also
need group-sequential stopping under log-rank increments, which the DSL does not yet cover).
Three report the design as written: the IMPACT weights depend on the re-estimated sample size, the
stage-1 follow-up of the MACiTEPH secondary depends on the interim decision, and the CanStem303C
event-count decision may read data other than the interim statistics. Each of these matches a
mechanism known to inflate the type~I error
\citep{cui1999modification,bauer2004modification,magirr2016sample}. We have not quantified the
inflation in these trials, and the full SAPs may resolve them. Structured prespecification would
remove the first kind: with every field the checker needs stated in advance, ``not enough
information'' is no longer a possible verdict. Regulators usually receive the full SAP, so this
asks for the prespecification they already require in a form that can be checked, not for
information they lack. What remains are design questions, which the checker settles within its
scope: a complete specification is either certified or rejected with a named condition. A
rejection means that a sufficient condition fails, not that the design inflates the error. For
the three designs above, it names a condition under which they would be certified: prespecified
weights for IMPACT, a prefixed follow-up cut-off for the MACiTEPH secondaries, and a
statistic-only interim decision for CanStem303C. TAPPAS shows the other outcome of a complete
specification: once its intersection test is found, the design is fully stated but outside the
DSL. Such designs (Section~\ref{sec:eval-unrep}) need simulation or manual review of their type~I
error claims until the DSL covers them, and each extension in Section~\ref{sec:planned} moves a
class of designs from review to checking.

\subsection{Screened trials outside the DSL}\label{sec:eval-unrep}

We did not encode the remaining 17 primary-screen trials: with the current DSL, any encoding would certify a
different procedure from the one in the protocol (Table~\ref{tab:unrep}). For six, the public
documents do not contain the procedure, which no extension of the DSL can resolve. The other
eleven each need a new soundness theorem rather than new syntax, since every DSL feature must be
backed by a proved bound. Seven of the seventeen also stop for efficacy at an interim
(SCTA01, PANAMO in its first protocol version, AMARANTH, COURAGE-ALS, DREAMM-8, TG4001 and
HYPERION); the verified two-stage boundary bound does not help them, because each has the primary
obstacle listed in the table. We leave these extensions to future work
(Section~\ref{sec:planned}).

\begin{table}[!tbp]
\centering\small
\begin{tabular}{@{}>{\raggedright\arraybackslash}p{3.1cm}r>{\raggedright\arraybackslash}p{5.0cm}>{\raggedright\arraybackslash}p{5.8cm}@{}}
\toprule
Category & $n$ & Trials & Why outside the DSL \\
\midrule
Non-Bonferroni intersections & 5 &
  SCTA01 \citep{scta012021protocol}, STOP-AKI \citep{stopaki2017sap},
  IG1104 \citep{flebogamma2023sap}, Pimodivir FLZ3001 \citep{pimodivir2020flz3001sap},
  PrecISE \citep{precise2024protocol} &
  Simes, Dunnett, max-$T$/Hochberg, or stage-1 Bonferroni combined with one stage-2 $p$-value (plus CanStem303C's full Hochberg gatekeeping) \\
Pooled promising-zone test & 3 &
  PORTICO \citep{portico2023sap}, COURAGE-ALS \citep{courageals2023protocol},
  DREAMM-8 \citep{dreamm82024protocol} &
  No combination test: pooled mixed-model repeated-measures (MMRM) analysis, Chen--DeMets--Lan conventional test \citep{chen2004increasing}, or stratified log-rank over several looks \\
Group-sequential only & 2 &
  PANAMO \citep{panamo2021protocol}, HYPERION \citep{hyperion2024protocol} &
  No adaptation (PANAMO), or promising-zone design replaced by group-sequential in an amendment (HYPERION) \\
More than two stages & 1 &
  AMARANTH \citep{amaranth2018protocol} &
  Adds a later efficacy look beyond two stages (and posted SAP deletes the multiplicity graph) \\
Procedure not in posted docs & 6 &
  Blinatumomab \citep{blina2019protocol}, PRONOUNCE \citep{pronounce2021protocol},
  TG4001 \citep{tg4001avelumab2023protocol}, REEF-D \citep{reefd2024protocol},
  ABBV-4083 \citep{abbv40832021protocol}, Rifasutenizol \citep{rifasutenizol2023synopsis} &
  Deferred to unposted/amended SAP or charter, deleted after enrollment stopped, synopsis only, or weights omitted (ABBV-4083 also tests an interim-selected arm at full level after a Part~1 test) \\
\bottomrule
\end{tabular}
\caption{The 17 screened trials not encoded in the DSL, grouped by primary obstacle.}\label{tab:unrep}
\end{table}

Across the 25 primary-screen trials, the two most common obstacles are the class of non-Bonferroni
intersection tests (six trials, counting CanStem303C) and documents that do not contain the
adaptive procedure (six). The non-Bonferroni cases are not covered by our closed Simes and Dunnett
closures, which apply the intersection test to the combined statistics: these trials apply Simes,
Dunnett or Hochberg \citep{hochberg1988sharper} within stage~1 and combine the resulting
intersection $p$-value with a
stage-2 $p$-value, which needs a separate stage-wise soundness theorem
(Section~\ref{sec:planned}). Interim efficacy stopping cuts across these categories: it
occurs in nine primary-screen trials, counting earlier protocol versions as in our inclusion rule
(A DUE and Vonoprazan-3002, certified with explicit two-stage boundaries, and the seven unencoded
trials above), as well as in VALOR. Beyond two stages it needs $K$-stage
group-sequential boundaries and the joint normal law of the stage-wise statistics.

The 10 remaining unencoded trials from the complementary screen
(\code{examples/screen/expand\_review.csv}) reinforce the same distribution of obstacles. Two
have more than two stages or multiple interim efficacy looks (WIZARD~201G, NCT03149003; PANTHER,
NCT03268954). Two combine a stage-wise intersection test with a stage-2 $p$-value: VIBRATO
(NCT03395184) uses Simes, with a prior interim alpha spend, and Brightline-1 (NCT05218499;
\citealp{brightline1_2024protocol}) adjusts
its stage-1 dose comparisons by Dunnett before combining them with the selected dose's stage-2
$p$-value (Protocol Appendix~10.2.1; its $0.0005$ interim spend is technical, with no planned
efficacy claim). The literature trial TAPPAS (Section~\ref{sec:eval}) has the same obstacle, with
a stage-wise Simes intersection. Three use pooled promising-zone sample-size re-estimation without a
combination test (GRAPHITE, NCT03657160; COVA, NCT04472728; CD12 leronlimab, NCT04347239, whose
SAP states that no type~I error adjustment is made). Finally, two rely on conditional or Bayesian
combination rules outside the current DSL (CGAM, NCT02438826, switching between CHW and MMRM;
BI~1819479, NCT06335303, combining Bayesian stratum $p$-values), and one defers its exact CHW
weights to an unposted interim SAP (LIFT-AD, NCT04488419). EASE has the same switch as CGAM,
between CHW and an unweighted CMH test; we encoded it conditionally (CHW on both branches), and
CGAM, whose primary analysis is an MMRM with a gated secondary, would need the same premise.

\subsection{Patterns and AI-generated variants}

The rest of the corpus in \code{examples/protocols/} consists of 15 \emph{literature design
patterns} encoding the designs of
\citet{bauer1994evaluation,cui1999modification,lehmacher1999adaptive,posch2005testing,bretz2006confirmatory,brannath2009confirmatory,klinglmueller2014adaptive,bretz2009graphical,muller2004general,magirr2016sample,pocock1977group,dunnett1955multiple}
(including valid and invalid Dunnett and group-sequential boundary regression cases),
and 25 \emph{AI-generated} variants authored by a large language model (LLM). Twenty of the variants are invalid or
outside the formalized fragment, and each one is rejected for a \emph{structural} reason:
\begin{itemize}
  \item interim-chosen weight options;
  \item a stage-2 log-rank statistic that includes the interim cohort;
  \item an explicit closure missing a dropped-arm intersection;
  \item a time-to-event secondary followed to the end of the adaptively extended trial;
  \item uncertified graphs;
  \item Fisher parameters exceeding the budget, including one whose exact level exceeds $\alpha$ by
  only $10^{-3}$;
  \item log-rank increments with an interim decision that also reads other data, or combined with
  reallocation or with Fisher's test;
  \item an unspecified interim efficacy stop, an invalid group-sequential boundary, or an
  under-adjusted Dunnett critical value;
  \item a Simes closure with an interim that drops arms.
\end{itemize}
All verdicts across the 57 protocols match the expected outcome (\code{examples/results.md},
regenerated by \code{examples/run\_eval.sh}; Lean~4 v4.36.0, Mathlib revision \code{fc4f59e}, 14
modules; checking all 57 protocols with an already built checker takes under 20 seconds on a laptop). The
pattern and AI-generated entries serve as a regression suite; the published trials are the
empirical evaluation. Because the authors wrote both the encodings and the expected verdicts, this
agreement verifies end-to-end consistency of the checker; evaluating encoding reliability across
independent statisticians is future work (Section~\ref{sec:planned}).

\paragraph{Encoding workflow.} The checker operates on \emph{declared} structure: which cohorts
the interim reads, which cohorts enter stage~2, and the stage-1 cut-offs. In our workflow, a
statistician translates the protocol prose into these fields and records the source passages
in each file; every certificate then lists \code{declared\_dataflow} among its explicit
assumptions.

\section{Limitations and Future Work}\label{sec:planned}

The current formalization covers two-stage adaptive designs with weighted-Bonferroni, co-primary,
closed Simes (under PRDS), and closed equicorrelated Dunnett closures, as well as explicit
two-stage group-sequential efficacy boundaries. Our two screens of 41 real adaptive trials identify
the main remaining extensions:
\begin{itemize}
  \item \textbf{$K$-stage designs ($K \ge 3$) and unposted boundaries.} Extending the Markov-kernel
  model by induction to $K \ge 3$ stages with multivariate normal group-sequential boundaries would
  cover multi-look trials such as AMARANTH, WIZARD~201G, and PANTHER; certifying VALOR would also
  require its interim efficacy boundary, which is not public.
  \item \textbf{Stage-wise intersection combination tests.} Several seamless trials (STOP-AKI,
  Pimodivir FLZ3001, SCTA01, VIBRATO, Brightline-1) and the enrichment trial TAPPAS apply Dunnett,
  Simes, or Bonferroni within a stage and then combine the resulting intersection $p$-value with a
  stage-2 $p$-value for the selected arm or population
  \citep{posch2005testing,bretz2006confirmatory}. Formalizing stage-wise intersection combination
  would complement our combined-statistic Simes and Dunnett closures.
  \item \textbf{Richer adaptive combinations.} Multi-hypothesis Fisher combination, graph
  re-planning after arm dropping, reallocation under log-rank increments, and protocol-level
  necessity theorems for weights, closure, and statistic-only increments decisions remain open.
  \item \textbf{Relaxing exact null premises.} \code{invNormal\_law} assumes exact conditional
  normality of $Z_2$, \code{bauerKoehne\_le} assumes exact uniformity of $p_1$, and the
  \code{PRDS} condition of \code{simes\_le} forces exactly uniform true-null $p$-values;
  extending them to one-sided stochastic dominance / super-uniformity would cover discrete and
  conservative tests and composite one-sided nulls ($\mu_i < 0$, not only $\mu_i = 0$).
  More broadly, the null laws are assumed exact, while the analyses of the encoded trials (logistic
  regression, log-rank, multiple comparison procedures and modelling (MCP-Mod;
  \citealp{bretz2005combining}), Gehan--Wilcoxon)
  are normal or uniform only asymptotically. For such analyses, a certificate establishes
  error control under the asymptotic null model; a robustness lemma bounding the FWER by $\alpha$
  plus the total-variation distance to the finite-sample joint null law would quantify any
  finite-sample departure.
  \item \textbf{Encoding reliability.} The guarantee depends on the declared structure. Measuring
  how consistently independent statisticians translate the same protocols into the DSL would
  quantify the main remaining practical risk.
\end{itemize}

\section{Related Work}\label{sec:related}

\paragraph{Statistics in Lean~4.}
\citet{deepmind2026formalpapers} formalize one-step preservation of regularity for Bretz graphs
without order independence or FWER control, non-adaptive closed testing with simultaneous
coverage of false-discovery envelopes, Stein's two-stage procedure with a data-dependent sample
size, and e-processes with Ville's inequality. \citet{statlean2026} formalize Holm--Bonferroni
bounds, e-values and conformal coverage. None of these states the conditional-error,
combination-test or adaptive-closure obligations that an adaptive confirmatory protocol declares.
\citet{brannath2026evalues} show on paper that conditional error functions and combination tests
are formally equivalent to e-value based sequential tests; that equivalence is not mechanized, so
the formalized Ville bound does not by itself discharge the guarantee of a declared adaptive design.

\paragraph{Protocol languages with formal backends.}
\code{StatClaim} \citep{manathunga2026statclaim} is the closest system: a declarative language for
study designs whose Lean backend proves supported type~I error, FWER and power claims and grades
evidence as proved, conditional, cited or author-declared, much as our verdicts separate proved
and trusted content. Its proved methods center on exact binomial tests. Planned interim analyses
are handled by a union bound over looks with each look's bound assumed, graphical procedures carry
a cited guarantee, and adaptive sampling policies are listed as future work. AdaptCert proves
what that design leaves cited or open for adaptive trials: strong FWER control for graphical
procedures, the Conditional Error Principle, combination tests, two-stage group-sequential efficacy
boundaries via verified bivariate normal quadrature, and adaptive closed testing (weighted
Bonferroni, Simes under PRDS, and equicorrelated Dunnett), and it checks the data-flow and cut-off
conditions they require. Multi-look ($K \ge 3$) group-sequential boundaries remain future work.

\paragraph{Program logics and simulation guarantees.}
Program logics such as \code{StatWhy} \citep{kawamoto2025statwhy} and its Python front-end
\code{Why3-py} \citep{tanaka2026why3py} verify whether hypothesis-testing programs invoke tests
correctly, and proof-carrying hypothesis testing \citep{rubindelanchy2026proof} certifies
individual tests against assumption classes. Continuous Simulation Extension
\citep{yang2022cse} turns grid simulations into rigorous bounds on strong type~I error for
adaptive designs, including Bayesian selection designs outside our DSL; its guarantee rests on
simulation and a model-shift bound rather than a machine-checked proof, and it evaluates a design's
operating characteristics rather than checking a protocol's declared structure.
In prior work we developed \code{dgptype} \citep{yang2026dgptype}, which certifies single-stage
data-generating process assumptions in Lean~4; \code{Bridge} reuses its proved Gaussian $p$-value
contract to discharge the null premise of \code{fwer\_le}.

\code{AdaptCert} is the first machine-checked formalization of the
Conditional Error Principle, adaptive combination tests, and adaptive closed testing for
confirmatory clinical trials.

\section{Conclusion}\label{sec:conclusion}

Confirmatory adaptive clinical trials rely on structural invariants---cohort separation, prefixed
stage-1 cut-offs, prespecified combination weights, and complete closed testing---that are easy to
violate or leave unstated in prose protocols. \code{AdaptCert} puts these invariants on a
machine-checked foundation in Lean~4, with zero \code{sorry} placeholders and standard axioms
only, and packages them into a verified protocol checker whose realizations are constrained by
the protocol's own structure. Of 44 real trials, drawn from the literature and from two
reproducible screens spanning \screenDocs{} posted ClinicalTrials.gov documents, 16 fall within the
DSL, and \code{adaptcert-check} certifies 12 of them: five directly from the posted parameters and
seven with additional assumptions, reconstructed parameters or restricted scope. It flags
structural and specification gaps in posted protocols. These gaps are either missing information
or design questions; prespecifying the protocol in the checker's structured form would remove the
first kind, leaving questions the checker settles within its scope. For each error-rate claim, the checker separates what is
proved from where the remaining uncertainty lies: in the listed assumptions and in the
correspondence between the encoding and the trial.

\section*{Code and data availability}
The Lean formalization, the \code{adaptcert-check} command-line tool, all 57 protocol encodings
with their source citations, the evaluation runner, and the screening scripts with their outputs
and per-candidate decisions are available at
\url{https://github.com/yangleicq/adaptcert} under the Apache-2.0 license.

\bibliographystyle{plainnat}
\bibliography{references}

\end{document}